\pdfoutput=1
\documentclass[conference,compsoc]{IEEEtran}
\usepackage[nocompress]{cite}
\usepackage{graphicx}
\usepackage{tikz}
\usepackage{amsmath}
\usepackage[color]{rocqdoc-ieee}
\usepackage[hidelinks]{hyperref}
\usepackage[capitalise,noabbrev]{cleveref}
\usepackage{mathtools}
\usepackage{mathpartir}
\usepackage[scaled=0.9]{helvet}

\newcommand{\textlog}[1]{\textsf{\upshape #1}}

\newcommand\fpfn{\xrightharpoonup{\smash{\raisebox{-.3ex}{\ensuremath{\scriptstyle\kern-0.25ex\textlog{fin}\kern-0.1ex}}}}}

\newcommand{\PUB}[2]{\ensuremath{\coqdocnotation{PUB}\langle
#1\coqdocnotation{,}\,#2\rangle}}
\newcommand{\upd}{\mathop{\vert\!\!\!\Rrightarrow}}
\newcommand{\tok}{\mathsf{tok}}
\newcommand{\sealtok}{\mathsf{seals}}
\newcommand{\prot}{\mathrel{\sqsubseteq}}
\newtheorem{theorem}{Theorem}

\begin{document}
\title{HyperCryptis: A Separation Logic for\\ Indistinguishability in
the Dolev--Yao Model}

\author{\IEEEauthorblockN{Chandradeep Dey}
\IEEEauthorblockA{Rochester Institute of Technology\\
Rochester, New York\\
Email: cd5489@rit.edu}
\and
\IEEEauthorblockN{Arthur Azevedo de Amorim}
\IEEEauthorblockA{Rochester Institute of Technology\\
Rochester, New York\\
Email: aaavcs@rit.edu}}

\maketitle
\thispagestyle{plain}

\begin{abstract}
  Cryptographic protocol verification in the symbolic model in the
  style of Dolev and Yao has been widely successful in verifying the
  security of large-scale real-world protocols. Cryptis, a logic
  based on the Iris separation logic framework, is a recent tool in
  this space, bringing modular verification of protocol components
  and composite verification with application-level properties proved
  in other Iris-based logics.

  In this paper, we present HyperCryptis, an extension of Cryptis
  based on Iris and ReLoC, a logic for program equivalence in the
  logical relations paradigm. We provide a mechanically checked
  implementation of the HyperCryptis logic in Rocq. We demonstrate
  HyperCryptis on IND-CPA and IND-CCA2 for randomized public-key
  encryption, real-or-random secrecy of the Needham--Schroeder--Lowe
  (NSL) session key, vote privacy for an election with any number of
  voters and candidates, and a key-value store running over an NSL
  session whose order of writes is hidden from the attacker.

  HyperCryptis brings stronger security properties, such as
  indistinguishability, to the interactive theorem-proving approach
  to the Dolev--Yao model. Our framework allows proving the
  equivalence of protocol runs compositionally and modularly for any
  number of participants, with concurrent sessions and diverging
  control flow, and in the presence of an active Dolev--Yao adversary.
\end{abstract}

\section{Introduction}
Cryptographic protocols govern the communication between software and
hardware such as web browsers and servers, database engines, instant
messaging applications and their providers, and mobile devices and
Bluetooth headsets. The correctness of these protocols is of utmost
importance, as incorrect protocols can lead to deficiencies in
service, breaches in privacy or confidentiality, data or financial
loss, and even malicious takeover of critical infrastructure.

Formal verification is a long-studied discipline to provide
guarantees of correctness and security for such cryptographic
protocols. Practitioners come up with mathematical statements that
encode the properties of interest and then use various techniques to
prove that a certain system lives up to these statements,
\emph{guaranteeing the absence} of entire classes of bugs. This
stands in contrast to testing, which can be used to instead detect
the presence of specific bugs.

There are two approaches to the formal verification of cryptographic
protocols. In the computational model of cryptography, the primitives
are usually probabilistic programs, with messages being bitstrings
and the adversary being a probabilistic polynomial-time Turing
machine. A property in this model is often a statement about the
probability of success of an attacker in performing some task. These
statements are precise, but their proofs are hard to scale to large protocols.

The symbolic model of cryptography, first proposed in the seminal work of Dolev
and Yao~\cite{DolevY83}, simplifies things by doing away with probabilities
and with the encoding of messages as bitstrings. Messages in the Dolev--Yao
model are symbolic terms, such as nonces, pairs, and ciphertexts, and
cryptographic primitives are assumed to be perfect. For example, we
might have that a ciphertext can only be decrypted with the correct
key and the decryption fails otherwise, with no probability
distributions involved. This simplification lends itself to the
verification of larger protocols, albeit with weaker properties.

The symbolic attacker, considered to be the network itself, is computationally
unbounded. It can send, receive, duplicate, drop, and delay messages
arbitrarily. It can construct and destruct its own messages and is only bound by
the perfect cryptographic assumptions. These assumptions are often written as
rewrite rules. For example, the attacker can pair any two messages that it
knows, forming $\langle x, y\rangle$, and the rules
$\mathsf{fst}(\langle x, y\rangle) \to x$ and
$\mathsf{snd}(\langle x, y\rangle) \to y$ let it take a pair apart again.
Similarly, the rule
$\mathsf{adec}(\mathsf{aenc}(x, \mathsf{pk}(k)), k) \to x$ says that a
ciphertext can be decrypted with the secret key $k$ that matches its public key
$\mathsf{pk}(k)$; since no rule applies to any other key, decryption with a
wrong key fails.

Among properties of interest, the most notable is arguably message
secrecy, which states that a term is impossible for the attacker to
construct. Another interesting property is agreement, which states
that honest parties agree on the protocol participants and secrets
under consideration.  Both are \emph{trace properties}: they can be checked by
looking at one execution of the protocol at a time.
Many security properties, however, are \emph{relational}: they compare two
runs of a protocol and
require that the attacker be unable to tell them apart.  Such
\emph{indistinguishability} properties include the real-or-random secrecy of a
session key, which says that the attacker cannot tell the key apart from a fresh
value (a stronger guarantee than the attacker being unable to derive the key),
vote privacy, which says that the attacker cannot tell which voter cast which
vote, and the confidentiality of encryption itself, which we study in detail in
the following sections.

The tools that prove indistinguishability verify \emph{models} of protocols,
written in a process calculus, and they limit how the two runs may differ.
This is no accident.  Even for trace properties, verification becomes
undecidable once the numbers of sessions and of fresh nonces are
unbounded~\cite{durgin_multiset_2004}, and equivalence
properties are even harder~\cite{cheval_deepsec_2024}.
DeepSec~\cite{cheval_deepsec_2024} therefore bounds the number of sessions.
ProVerif~\cite{blanchet_modeling_2016} and Tamarin~\cite{meier_tamarin_2013}
handle an unbounded number of sessions, but prove
diff-equivalence~\cite{BlanchetAF08}, which requires the two runs to have the
same structure and to take the same steps.  Squirrel~\cite{baelde_interactive_2021} is
interactive and gives computational guarantees, but it also works on models,
and the two runs must execute in lockstep.  For example, a recent ProVerif framework for Internet
voting~\cite{cheval_simultaneously_2026} proves vote privacy in a model whose tally outputs the decrypted votes; to fit diff-equivalence, the model swaps the two ballots by hand, and
this step is justified on paper.  In exchange, the framework is automatic, and
its attacker may corrupt voters and election authorities, which our case
studies do not cover.  Frameworks such as
DY*~\cite{bhargavan_dy_2021,wallez_dy_2026} and
Cryptis~\cite{azevedo_de_amorim_cryptis_2026}, on the other hand, verify
protocols written as programs, modularly and with machine-checked proofs, but
only for trace properties.

This paper presents HyperCryptis, a logic that proves indistinguishability in the symbolic model, against an active attacker, for protocols written as programs, and that composes
such a proof with the proof of an application that uses the protocol.  As far as
we are aware, neither has been done before.  In HyperCryptis, protocols
are programs in a higher-order language with state and concurrency, and proofs
compose like ordinary program proofs.  We prove, for instance, that an attacker
cannot tell in which order a client writes to a key-value store that runs over a
session of the Needham--Schroeder--Lowe protocol (NSL), reusing our proof of NSL
unchanged.  We also prove that an election hides who voted for whom, for any number of voters, where the tally is computed by a program that counts the votes in a balanced tree.

Such proofs are hard because the attacker can test the messages that it
receives.  It can compare them with each other and with messages that it builds
itself, and every such test must give the same answer in both runs, at any
point in time.  HyperCryptis handles this by pairing each message that the
attacker may see in one run with a counterpart in the other.  The pairing is
one-to-one, so equality tests agree, and it is decided as late as possible.  A
value that is hidden inside a ciphertext receives its counterpart only when the
attacker gains access to it.  This \emph{laziness} is what lets a proof pair the
session key of one run with a fresh, unrelated key of the other, as
real-or-random secrecy requires.

In summary, we make the following contributions:
\begin{itemize}
  \item HyperCryptis, a relational separation logic for indistinguishability in
    the symbolic model, built on Cryptis and ReLoC.  To our knowledge, it is the
    first program logic for symbolic indistinguishability of protocols written
    as programs with higher-order functions, state, and concurrency.
  \item A mechanization of HyperCryptis in Rocq~\cite{hypercryptis_artifact}.
    Our mechanization includes an \emph{adequacy} result that guarantees that
    any HyperCryptis proof of indistinguishability yields a self-contained
    statement about the operational semantics of the corresponding protocols.
  \item A demonstration of HyperCryptis on several case studies, all
    mechanized: IND-CPA and IND-CCA2, real-or-random secrecy for NSL, vote
    privacy, and a key-value store over NSL.
\end{itemize}

\subsubsection*{Structure of the paper}

\cref{sec:background} reviews indistinguishability
(\cref{sec:bg-indistinguishability}) and the frameworks that HyperCryptis builds
on: Iris, Cryptis, and ReLoC
(\cref{sec:bg-iris,sec:bg-cryptis,sec:bg-reloc}).  \Cref{sec:by-example}
introduces HyperCryptis through non-deterministic public-key encryption: it
explains the challenges of relating two encryptions and the ghost state that
addresses them (\cref{sec:design-aenc}), and then proves the IND-CPA game
secure against any attacker that interacts with it over the network
(\cref{sec:design-ind-cpa}).  \Cref{sec:proof-rules} presents the remaining
proof rules, \cref{sec:case-studies} describes our mechanized case studies,
\cref{sec:related} discusses related work, and \cref{sec:conclusion} concludes.

\section{Background}
\label{sec:background}

\subsection{Indistinguishability}
\label{sec:bg-indistinguishability}

In the computational model of cryptography, the confidentiality of encryption
is usually phrased as a game between a challenger and an
adversary~\cite{goldwasser_probabilistic_1984,bellare_relations_1998}.  In the IND-CPA game
(indistinguishability under chosen-plaintext attacks), the challenger generates
a key pair $(\mathit{pk}, \mathit{sk})$ and gives the public key
$\mathit{pk}$ to the adversary.  The adversary picks two messages $m_0$ and
$m_1$ of the same length, and the challenger flips a coin $b$ and returns the
encryption of $m_b$ under $\mathit{pk}$.  The adversary then guesses $b$.  An
encryption scheme is IND-CPA secure if no probabilistic polynomial-time
adversary can guess $b$ with probability significantly better than $1/2$; that
is, its \emph{advantage} $|\Pr[\text{guess} = b] - 1/2|$ is negligible in the
security parameter.  The stronger IND-CCA2 game (indistinguishability under
adaptive chosen-ciphertext attacks) additionally gives the adversary a
decryption oracle, which it can query before and after receiving the challenge
ciphertext on any ciphertext other than the challenge itself.

An equivalent way of stating these definitions is to run the game twice, once
with $b = 0$ and once with $b = 1$, and to require that the adversary's output
have nearly the same distribution in both runs.  This formulation generalizes
beyond encryption: many security properties say that the attacker cannot tell
two executions of a system apart.  In the symbolic model, where there are no
probabilities, this idea is captured by \emph{observational equivalence}: two
protocols are equivalent if they cannot be distinguished by any context, where
the context plays the role of an active
attacker~\cite{abadi_applied_2017}.
Observational equivalence and variants such as trace equivalence have been used
to state strong secrecy, vote privacy, anonymity, and
unlinkability~\cite{ArapinisCD12,cortier_type_2017}.  Symbolic proofs of equivalence can also be given a computational meaning, for instance with the symbolic attacker of Bana and Comon-Lundh~\cite{BanaC14}, which may do anything that the cryptographic assumptions do not rule out.

In HyperCryptis, both protocols and attackers are programs.  The attacker is an
arbitrary program that interacts with the protocol over the network, and we
compare two versions of a protocol, such as the IND-CPA game with $b = 0$ and
with $b = 1$, by running each of them against the same attacker.  Because the
symbolic model has no probabilities, we compare the \emph{possible} outcomes of
the two runs rather than their distributions: every result that the attacker
can obtain against one version, it must also be able to obtain against the
other.  The possible outcomes range over every scheduling of the threads and
every choice of the attacker, and the comparison observes neither timing nor whether a run
terminates.  Our notion is weaker than observational equivalence, which also requires
each protocol to match the steps of the other as they run.
Diff-equivalence~\cite{BlanchetAF08} is stronger still, since it requires the
two runs to take the same steps~\cite{abadi_applied_2017}, whereas our proofs only require the runs to agree on the messages that they
exchange with the network.

\subsection{Iris}
\label{sec:bg-iris}

Iris~\cite{jung_iris_2018} is a framework for higher-order
concurrent separation logic, mechanized in Rocq.  As in other separation
logics~\cite{Reynolds02}, Iris propositions describe the \emph{resources} that
a piece of code owns.  The points-to assertion $\ell \mapsto v$ says that we
own the heap location $\ell$, which currently stores the value $v$.  The
separating conjunction $P \ast Q$ says that the resources can be split into
two disjoint parts, one satisfying $P$ and the other $Q$, and the magic wand
$P \wand Q$ says that adding resources satisfying $P$ yields resources
satisfying $Q$.  Some resources can be shared instead of owned
exclusively.  For example,
the read-only points-to assertion $\ell \mapsto_{\Box} v$ says that $\ell$ holds
$v$ and will never be modified.  Such propositions are \emph{persistent} and
can be freely duplicated.  We write $\Box P$ to say that $P$ holds
using only duplicable resources, which makes $\Box P$ persistent.

Besides the heap, Iris lets us define our own \emph{ghost state}: logical
resources that do not exist at run time, but that we can use to keep track of
information in proofs.  For example, a \emph{ghost map} named $\gamma$ is a
table that exists only in the proof.  One party owns the whole table, written
$\bullet_\gamma\, m$, and other parties can own individual rows, written
$k \gmapsto_\gamma v$.  Whoever owns a row knows that the table maps $k$ to
$v$, and nobody can change the row without owning both the row and the table.
Such changes are \emph{ghost updates}, and we write $\upd P$ for a ghost update
that produces $P$.  In general, ghost state is described by a \emph{camera}, an
algebraic structure that says how two pieces of ghost state compose and which
compositions are valid.  The composition $x \cdot y$ is what two parties know
when they put their pieces $x$ and $y$ together.  Two pieces that are owned at
the same time always have a valid composition, so owning a piece rules out
every piece that is incompatible with it.
Iris's ghost state is
\emph{higher-order}, and so resources
may themselves contain Iris propositions.  Higher-order ghost state makes it possible to define 
\emph{first-class invariants} $\boxed{P}^{\mathcal{N}}$: persistent assertions saying that
$P$ holds at all times, which any thread may open for the duration of an atomic
step, provided it restores $P$ afterward.

The program logic of Iris can
be instantiated with any language that has a suitable operational semantics.
Iris comes with HeapLang, an untyped ML-like language with higher-order
functions, references, and fine-grained concurrency through \hlkw{fork} and
atomic compare-and-swap; Cryptis, ReLoC, and HyperCryptis all use it.  Program
behavior is specified with \emph{weakest
preconditions}: $\mathrm{WP}\ e\ \{v.\ \Phi\ v\}$ holds if the program $e$
runs safely, without getting stuck, and if it terminates with a value $v$,
then $\Phi\ v$ holds.  The \emph{adequacy} theorem of Iris turns such a proof
into a statement about the operational semantics: if
$\mathrm{WP}\ e\ \{v.\ \varphi(v)\}$ holds for a pure predicate $\varphi$, then
every execution of $e$ is safe, and every value that it terminates with
satisfies $\varphi$.

\subsection{Cryptis}
\label{sec:bg-cryptis}

Cryptis~\cite{azevedo_de_amorim_cryptis_2026} extends Iris with reasoning
principles for the symbolic model of cryptography.  Messages are represented by
an inductive type of \coqdocinductive{term}s (\cref{fig:term}), which
includes integers, pairs, nonces, keys (symmetric or asymmetric),
sealed terms (ciphertexts, signatures), and hashes, along with terms
for Diffie--Hellman exponentiation,
which we omit for brevity.  Terms are
encoded as HeapLang values, and the cryptographic primitives are
ordinary HeapLang
functions on them: encrypting a payload \coqdocvar{t} under a public key
\coqdocvar{pk}, for instance, simply builds a \coqdocconstructor{TSeal} term
from \coqdocvar{pk} and \coqdocvar{t}.
\begin{figure}[!t]
  \small
  \input{term_inductive}
  \caption{Cryptis terms, without the constructor for Diffie--Hellman terms.}
  \label{fig:term}
\end{figure}

The central predicate of Cryptis is \coqdocdefinition{public}~\coqdocvar{t},
which says that the term \coqdocvar{t} may be known by the attacker.
\coqdocdefinition{public} is closed under the operations that the
attacker can perform: integers are always public; a pair is public exactly when
both of its components are; a nonce is public according to a predicate fixed
when it is generated; and a sealed term is public if the attacker could have
built it from public parts, or if it was produced by an honest party that
followed the protocol. Cryptis models the network as an attacker
that may send any public term and receive any term: sending a message
requires proving
that it is \coqdocdefinition{public}, and receiving one yields a
\coqdocdefinition{public} term.  Secrecy, for instance, is proved by showing
that a term can never become public.

Finally, Cryptis lets proofs attach ghost state to terms, which allows programs
to coordinate their actions through session keys and other cryptographic
materials.  When a nonce is generated, its creator receives a \emph{token} for
every term built from the new nonce and older ones.  None of these terms can
have been used before, so nobody else can hold a token for them.  A token is
indexed by namespaces and can be split along them.  Spending the part of the
token of a term \coqdocvar{t} for a namespace $\mathcal{N}$ permanently
associates \coqdocvar{t} with a value \coqdocvar{x}, which we call the
\emph{metadata} of \coqdocvar{t} under $\mathcal{N}$.  Since a term receives its
tokens at most once, it has at most one metadata item under each namespace.
This gives protocols a way to associate unique, persistent information with
terms, such as the session that a nonce belongs to.

\subsection{ReLoC}
\label{sec:bg-reloc}

ReLoC~\cite{frumin_reloc_2021} is a relational logic built on Iris.  The judgment
$e \precsim e' : A$ says that the program $e$ on the left can be
matched by the program $e'$ on the right: $e$ runs safely, and
whenever $e$ terminates with a
value $v$, $e'$ can terminate with a value $v'$ such that $A\ v\ v'$ holds.
Here $A$ is an Iris relation on values that says how the results of the two
programs must be related.  Throughout the paper, primed names such as $e'$ and
$v'$ refer to the right-hand run.  For example,
\coqdocdefinition{lrel\_bool} relates
each boolean with itself, so
$e \precsim e' : \coqdocdefinition{lrel\_bool}$ says that every boolean that
$e$ can return, $e'$ can return as well.  The relation $A \to B$ relates two
functions $f$ and $f'$ if
\[
  \Box\, \forall v\, v'.\ A\ v\ v' \wand (f\ v \precsim f'\ v' : B),
\]
that is, if they map arguments related by $A$ to results related by $B$, no
matter how many times they are called.

To prove the $\precsim$ judgment, we execute the left program step by step, as
in a weakest precondition, and we take steps of the right program whenever we
choose, so that by the time the left program terminates, the right one has
reached a related value.  The two programs play different roles because of what
the judgment says.  Every execution of the left program must be matched, so we
reason about it as a weakest precondition does, for all of its executions at
once.  The right program only needs one matching execution, so we choose which
steps it takes, including how its nondeterministic choices and its threads are
resolved.

ReLoC can prove \emph{contextual refinement} in typed
languages.  A context $C$ is a program with a hole, such as an attacker that
interacts with whatever code is put in the hole.  The refinement
$e \ctxrefines e' : \tau$ holds if, for every well-typed context $C$ that
returns a boolean, every boolean that $C[e]$ can return, $C[e']$ can return as
well.  Contextual equivalence, $e \ctxequiv e' : \tau$, is refinement in both
directions.  ReLoC interprets each type $\tau$ as a relation
$\mathopen{[\![} \tau \mathclose{]\!]}$ built as above, and its soundness
theorem says that a proof of
$e \precsim e' : \mathopen{[\![} \tau \mathclose{]\!]}$ implies
$e \ctxrefines e' : \tau$.  Most of our programs do not use a type system, and
for them ReLoC serves as a general-purpose relational logic.

\section{HyperCryptis by Example}
\label{sec:by-example}

How can two runs that encrypt different messages look the same to an attacker
that controls the network?  We answer this question for one primitive,
\coqdocdefinition{nondet\_aenc}.  We present its proof rule and the ghost state
that justifies it, and then prove the IND-CPA game secure.

\subsection{Non-deterministic public-key encryption}
\label{sec:design-aenc}

Indistinguishability properties such as IND-CPA need encryption that is not
deterministic.  Otherwise, the attacker could tell apart two runs that encrypt
different messages simply by encrypting both candidate messages itself and
comparing the results with the ciphertext that it receives.  Real encryption
schemes prevent this comparison by randomizing every encryption.  The symbolic model
has no randomness, so HyperCryptis provides \coqdocdefinition{nondet\_aenc}
(\cref{fig:nondet-aenc}), a thin wrapper around the \coqdocdefinition{aenc}
primitive of Cryptis that pairs the payload with a fresh nonce.  The attacker
cannot predict the nonce, so it cannot recompute the ciphertext.
\begin{figure}[!t]
  \small
  \input{nondet_aenc}
  \caption{Non-deterministic public-key encryption.}
  \label{fig:nondet-aenc}
\end{figure}

HyperCryptis relates the two runs with the predicate $\PUB{t}{t'}$
(\cref{fig:public-lemmas}), which says
that the attacker may learn $t$ in the left run and $t'$ in the right one
without being able to tell the runs apart.  The two runs may only send messages
related in this way.  \Cref{fig:nondet-aenc-rule} shows a simplified version of
the proof rule for \coqdocdefinition{nondet\_aenc}, which is all that the proof
of IND-CPA in \cref{sec:design-ind-cpa} needs to know about
\coqdocdefinition{nondet\_aenc}.
The rule relates two calls whose public keys are related, and it concludes that
the resulting ciphertexts are related by \coqdocdefinition{lrel\_term}, which relates two HeapLang values
when they are terms related by $\PUB{\cdot}{\cdot}$.  The second premise of the rule says that the messages $m$ and $m'$ must
be related if the secret keys are.  We apply the rule to secret keys that never reach the attacker.  The
hypothesis of the premise is then contradictory, so the premise holds for
\emph{arbitrary} messages, which lets us encrypt unrelated messages in the two
runs.  The rest of this subsection explains why the rule is sound, and
how $\PUB{\cdot}{\cdot}$ is defined.
\begin{figure}[!t]
  \small
  \input{public_lemmas}
  \medskip
  \input{lrel_term}
    \caption{\(\PUB{\cdot}{\cdot}\) on terms (selected cases) and on values.}
  \label{fig:public-lemmas}
\end{figure}
\begin{figure}[!t]
      \small
  \[
    \inferrule
    {\PUB{\coqdocdefinition{pkey}~\coqdocvar{sk}}{\coqdocdefinition{pkey}~\coqdocvar{sk}'}
      \\
      \Box\,(\PUB{\coqdocvar{sk}}{\coqdocvar{sk}'} \to
    \PUB{\coqdocvar{m}}{\coqdocvar{m}'})}
    {{
        \begin{array}{@{}l@{}}
          \coqdocdefinition{nondet\_aenc}~(\coqdocdefinition{pkey}~\coqdocvar{sk})~\coqdocvar{m}
          \precsim{} \cr
          \quad
          \coqdocdefinition{nondet\_aenc}~(\coqdocdefinition{pkey}~\coqdocvar{sk}')~\coqdocvar{m}'
          : \coqdocdefinition{lrel\_term}
    \end{array}}}
  \]
  \caption{Proof rule for \coqdocdefinition{nondet\_aenc}.}
  \label{fig:nondet-aenc-rule}
\end{figure}

Supporting this rule is challenging because the attacker can compare
terms for equality, and every comparison must give the same result in both
runs.  This requirement is specific to indistinguishability and has no analogue
in Cryptis.  It raises three challenges.

\emph{Equality now.}  When the attacker holds two terms, comparing them
must give the same answer in both runs: if $\PUB{m_0}{m_0'}$ and
$\PUB{m_1}{m_1'}$, then $m_0 = m_1$ if and only if $m_0' = m_1'$.  Thus,
$\PUB{\cdot}{\cdot}$ behaves as a \emph{partial bijection}.
Maintaining it forces us to reason about freshness, since a newly
created term must not be equal to any term that the attacker already holds.

\emph{Equality as traces evolve.}  What the attacker can compare
depends on what it has learned so far, and this grows as the protocol
runs.  A ciphertext whose decryption key is secret is opaque to the
attacker, which cannot look inside it and can only compare it as a whole.
It stays opaque only as long as the attacker learns neither the decryption
key nor the whole payload.  If the attacker learns the payload, it can
rebuild the ciphertext with the encryption key and compare the result with
the ciphertext that it received, which would tell apart two runs that
encrypted unrelated payloads.  With \coqdocdefinition{nondet\_aenc}, the
payload includes a fresh nonce, so the ciphertext stays opaque as long as
that nonce does.

If the decryption key leaks, the
ciphertext becomes
transparent to the attacker, which can decrypt it and compare its payload
with any other term, so from then on the two payloads must be related.  For
instance, a protocol that encrypts $0$ in one run and $1$ in the other, and
later publishes its decryption key, lets the attacker decrypt both ciphertexts
and see different integers.

\emph{Equality of hidden components.}  The attacker may later gain
access to the components of a term that it cannot open yet, and compare
them with other terms, so their counterparts in the two runs must agree as
well.  Fixing a counterpart for every component of a term as soon as the
term is sent would be sound, but too strict.  Real-or-random secrecy
(\cref{sec:cs-nsl}) is the main example.  A session key is derived from nonces
that the parties exchange inside encrypted messages.  If these nonces received
their counterparts when the messages were sent, the session key of one run
could only be related to the session key of the other, and never to the fresh
key that the game reveals instead.  \Cref{fig:nested} shows the same phenomenon
in a few lines.  \coqdocdefinition{nested} encrypts a message together with two
fresh nonces \coqdocvar{n$_0$} and \coqdocvar{n$_1$}, and afterward sends
\coqdocvar{n$_0$} when \coqdocvar{b} is true and \coqdocvar{n$_1$} otherwise.
This code is secure as long as the decryption key stays secret, yet, when
\coqdocvar{b} differs between the runs, it relates \coqdocvar{n$_0$} on the
left to \coqdocvar{n$_1'$} on the right.  The partial bijection must therefore
hold strictly for the terms that the attacker holds as a whole, and only lazily
for their components: a component is fixed to a counterpart only when it
becomes accessible.

\subsubsection{The state maps}
Our ghost state answers these challenges with four ingredients.  Fresh links
keep $\PUB{\cdot}{\cdot}$ a partial bijection, for the first challenge.
Secret terms and protection chains record what stays opaque as the trace
evolves, for the second.  Lazy links postpone the choice of a counterpart for
hidden components, for the third.  We present the other three here and the
protection chains in \cref{sec:design-chains}.

\begin{figure}[!t]
  \centering
\begin{tikzpicture}[
    x=1.15cm, y=1.1cm,
    st/.style={inner sep=2pt},
    invalid/.style={st, text=black!55},
  every path/.style={thin}]
  \node[st] (prt)  at (-1, 0) {\coqdocconstructor{Pending} \coqdocvar{t$_0$}};
  \node[st] (prt') at ( 1, 0) {\coqdocconstructor{Pending} \coqdocvar{t$_1$}};
  \node[st] (pbt)  at (-2, 1) {\coqdocconstructor{PublicLink}
  \coqdocvar{t$_0$}};
  \node[st] (sec)  at ( 0, 1) {\coqdocconstructor{Secret}};
  \node[st] (pbt') at ( 2, 1) {\coqdocconstructor{PublicLink}
  \coqdocvar{t$_1$}};
  \node[invalid] (inv) at (0, 2) {\coqdocconstructor{Invalid}};
  \draw (prt) -- (pbt)  (prt) -- (sec)  (prt') -- (sec)  (prt') -- (pbt');
  \draw[densely dashed, black!55] (pbt) -- (inv)  (sec) -- (inv)
  (pbt') -- (inv);
\end{tikzpicture}
  \caption{The \coqdocinductive{state} camera.  Two states compose to their least
  upper bound.}
  \label{fig:state-camera}
\end{figure}
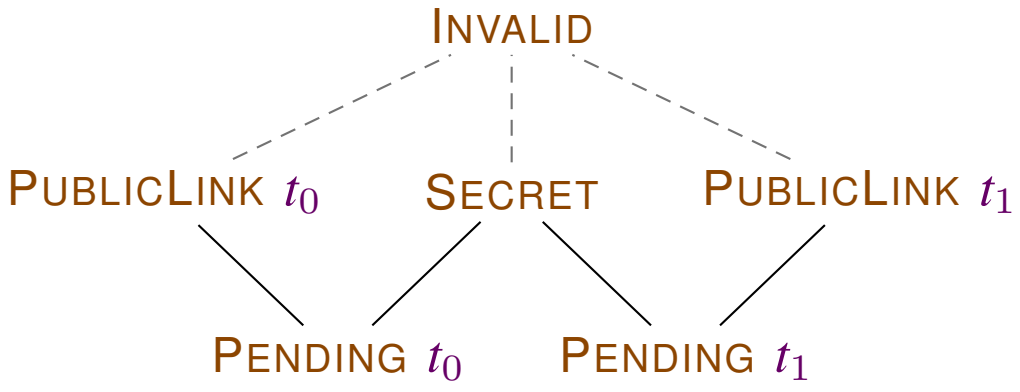

\emph{Fresh links.}  The conclusion of the
\coqdocdefinition{nondet\_aenc} rule relates two ciphertexts that did not exist
before the call.  This is sound because their nonces are fresh, so no term that
the attacker holds can be equal to either ciphertext.  To keep
$\PUB{\cdot}{\cdot}$ a partial bijection afterward, we must record that the two
ciphertexts are now counterparts, and never give either of them another one.
HyperCryptis therefore keeps two ghost maps, one for each run, from terms to
elements of the \coqdocinductive{state} camera of \cref{fig:state-camera}.
Each run has its own map, its own tokens, and its own predicates.  Those of
the right run mirror those of the left run, so we only describe the left ones.
We write \(\coqdocvar{t} \gmapsto \coqdocvar{s}\) when the map of the left run
records the state \coqdocvar{s} for the term \coqdocvar{t}, and we use the same
notation with primed terms for the right run.  The rule records
\(\coqdocvar{c} \gmapsto \coqdocconstructor{PublicLink}~\coqdocvar{c}'\) on the
left and
\(\coqdocvar{c}' \gmapsto \coqdocconstructor{PublicLink}~\coqdocvar{c}\) on the
right.  We give names to such pairs of entries:
\begin{align*}
  \coqdocdefinition{publicly\_linked}~\coqdocvar{t}~\coqdocvar{t}' \eqdef{}
  & \coqdocvar{t} \gmapsto \coqdocconstructor{PublicLink}~\coqdocvar{t}' \ast{}\\
  & \coqdocvar{t}' \gmapsto \coqdocconstructor{PublicLink}~\coqdocvar{t}\\
  \coqdocdefinition{linked}~\coqdocvar{t}~\coqdocvar{t}' \eqdef{}
  & \coqdocvar{t} \gmapsto \coqdocconstructor{Pending}~\coqdocvar{t}' \ast
  \coqdocvar{t}' \gmapsto \coqdocconstructor{Pending}~\coqdocvar{t}
\end{align*}

Owning an entry \(\coqdocvar{t} \gmapsto \coqdocvar{s}\) means that the state of
\coqdocvar{t} is \coqdocvar{s}, or a state that \coqdocvar{s} can grow into.
The camera says how states grow.  For distinct terms \coqdocvar{t$_0$} and
\coqdocvar{t$_1$}, its composition satisfies
\begin{align*}
  \coqdocconstructor{Pending}~\coqdocvar{t$_0$} \cdot
  \coqdocconstructor{PublicLink}~\coqdocvar{t$_0$} &=
  \coqdocconstructor{PublicLink}~\coqdocvar{t$_0$}\\
  \coqdocconstructor{Pending}~\coqdocvar{t$_0$} \cdot
  \coqdocconstructor{Pending}~\coqdocvar{t$_1$} &=
  \coqdocconstructor{Secret}\\
  \coqdocconstructor{Pending}~\coqdocvar{t$_0$} \cdot
  \coqdocconstructor{Secret} &= \coqdocconstructor{Secret}\\
  \coqdocconstructor{PublicLink}~\coqdocvar{t$_0$} \cdot
  \coqdocconstructor{Secret} &= \coqdocconstructor{Invalid}
\end{align*}
and every state composed with itself is unchanged.
\coqdocconstructor{Invalid} is the only invalid state, so two entries whose
composition is \coqdocconstructor{Invalid} can never be owned together.

The invariant of HyperCryptis owns the two maps, and we own the entries that we
know about.  To add an entry for a term, we must show that the map has none for
it yet.  Cryptis provides what we need for this (\cref{sec:bg-cryptis}).  A
term comes with a token when it is generated, and a part of a token can be
spent only once.  HyperCryptis reserves a part of the token of each term for its
entry in the state map, and adds a second copy of the tokens for the terms of
the right run.  Adding the entry of \coqdocvar{t} spends this part.  In most
cases, it is a part of the token of \coqdocvar{t} itself.  When \coqdocvar{t} is
of the form \coqdocconstructor{TSeal}~\coqdocvar{k}~\coqdocvar{t$_1$}, however,
it is a part of the token of the seed of the key \coqdocvar{k}, under a
namespace that depends on the payload \coqdocvar{t$_1$}, so that different
ciphertexts under the same key use different parts.  The payload of a
\coqdocconstructor{TSeal} may contain nonces generated by other parties, or it
might be a constant, which gets no tokens at all.  This special case ensures
that the token of the seed of the key is enough, regardless of the payload.

\emph{Secret terms.}  The second premise lets us relate
ciphertexts of \emph{unrelatable} payloads, such as two different integers that
the attacker could tell apart by comparing them with an integer of its own.
This is sound only if the attacker can never decrypt them, so the decryption
keys must never reach the attacker.  We mark such decryption keys
\coqdocconstructor{Secret}.  This state is incompatible with
\coqdocconstructor{PublicLink}, so a \coqdocconstructor{Secret} term is related
to nothing by $\PUB{\cdot}{\cdot}$.  In particular, the hypothesis
$\PUB{\coqdocvar{sk}}{\coqdocvar{sk}'}$ of the second premise is contradictory
for \coqdocconstructor{Secret} keys, which is why the premise then holds for
arbitrary messages.  \coqdocdefinition{opaque\_l}~\coqdocvar{t} says that the
attacker cannot build \coqdocvar{t} or break it into pieces in the left run,
either because \coqdocvar{t} is a nonce, or because appropriate components of
\coqdocvar{t} are \coqdocconstructor{Secret}; for a public-key ciphertext, these are its decryption key and its payload.  \coqdocdefinition{opaque\_r} means the same on
the right.

\emph{Lazy links.}  The payloads of the two ciphertexts are hidden from the
attacker when the rule is applied, but they are not independent of each other.
If one run ever reveals its payload, the attacker can rebuild that ciphertext
and compare it with the one that it received, so the other run must reveal the
counterpart.  Following the third challenge, we link the payloads and their
components lazily through \coqdocconstructor{Pending}.  The entry
\(\coqdocvar{t} \gmapsto \coqdocconstructor{Pending}~\coqdocvar{t}'\) says that
\coqdocvar{t} is linked to \coqdocvar{t}$'$ lazily.  We can update it to
\coqdocconstructor{PublicLink}~\coqdocvar{t}$'$ when the attacker learns
\coqdocvar{t}, or to \coqdocconstructor{Secret} when we decide that it never
will.  Two \coqdocconstructor{Pending} entries with different partners compose
to \coqdocconstructor{Secret}, because a term that is lazily linked to two
different terms can never be revealed without letting the attacker tell the
runs apart.  Since \coqdocconstructor{Pending} grows into
\coqdocconstructor{Secret}, two terms that are secret in their runs also satisfy
\coqdocdefinition{linked}~\coqdocvar{t}~\coqdocvar{t}$'$.
\begin{figure}[!t]
  \small
  \input{recursive_counterexample}
  \caption{Fixing the components of sent terms eagerly is too strict.}
  \label{fig:nested}
\end{figure}

\emph{The relation.}  We can now define \(\PUB{\cdot}{\cdot}\) in terms of these entries.
\Cref{fig:public-lemmas} states the definition as one unfolding
lemma for each kind of term.  Two terms are related in one of two ways: either
the attacker can build them in the same way from related parts, or they are
\coqdocdefinition{publicly\_linked}, which records that the two runs sent them
as counterparts.  Integers are related only when they are equal, and pairs when
their components are.  Nonces have no parts, so they are related when they are
\coqdocdefinition{publicly\_linked}.  Keys of the same type are related either
when their seeds are, or when the keys are \coqdocdefinition{publicly\_linked}
and their seeds are \coqdocdefinition{linked}, so that a key can be public while
its seed stays secret.  In the second case, a decryption or signing key also
requires its public counterpart to be related, because the attacker can
compute one from the other.

The case of sealed terms is the largest, and the figure only shows it for
asymmetric encryption.  Two of them are related when their
keys and payloads are, as when the attacker builds them.  Otherwise, they must
be \coqdocdefinition{publicly\_linked}, and one of two conditions must hold.
The first is that both are opaque.  The attacker can then neither open nor
rebuild them, and nothing is required of their payloads.  The second is that
their keys are \coqdocdefinition{linked}, with a requirement on the payloads
that depends on the kind of key.  Encryptions need their payloads to become
related whenever the keys that open them are.  For asymmetric encryption, the
payloads must also be related or
\coqdocdefinition{linked} already, so that the attacker cannot tell the runs
apart by encrypting a guess and checking for equality.  Anyone can read a signed payload, so signatures need
their verification keys and payloads to be related outright.  Under $\Box$, the
implication of the figure is equivalent to the magic wand of our rules.

\subsubsection{The protection chains}
\label{sec:design-chains}
The second challenge remains: a hidden term stays hidden only while the
attacker cannot rebuild it.  The attacker can
rebuild a term once it holds all
of its immediate subterms.  A term that is \coqdocconstructor{Pending} or
\coqdocconstructor{Secret} therefore needs an immediate subterm that is hidden
as well, unless it is a fresh nonce, which the attacker cannot guess.  We call
this subterm the \emph{protector} of the term, and we write
$\coqdocvar{t} \prot \coqdocvar{s}$ when \coqdocvar{s} protects \coqdocvar{t}:
the attacker cannot have built \coqdocvar{t}, because it does not hold
\coqdocvar{s}.  The notation says that \coqdocvar{t} is no more secret than
\coqdocvar{s}, since \coqdocvar{t} may reach the attacker once \coqdocvar{s}
does.  The protector must be hidden for the same reason, so it is a fresh nonce
or has a protector of its own.  Protection thus forms chains that end in fresh
nonces.  For example, the payload of \coqdocdefinition{nondet\_aenc} pairs a
fresh nonce \coqdocvar{n} with the message \coqdocvar{m}.  The payload is
\coqdocconstructor{Pending}, and the nonce protects it:
$\langle \coqdocvar{n}, \coqdocvar{m} \rangle \prot \coqdocvar{n}$.

The invariant keeps the chains intact as terms become public.  A term can
become \coqdocconstructor{PublicLink} only when it protects nothing.  Before a
proof reveals a protector, each term that it protects must either become
\coqdocconstructor{PublicLink} as well or move to another immediate subterm
that is still hidden.  In \coqdocdefinition{nested} (\cref{fig:nested}), the
payload contains two fresh nonces, and either of them can start its protection
chain.  The run that sends \coqdocvar{n$_0$} lets \coqdocvar{n$_1$} protect the
payload, and the run that sends \coqdocvar{n$_1$} lets \coqdocvar{n$_0$} do so,
so the payload stays hidden in both.  A \coqdocconstructor{Secret} term never
becomes public.  Its protector can thus be revealed only if another subterm
takes over, and stays hidden for good otherwise.  To record the chains, the
second piece of our ghost state consists of two more maps, one for each run,
from each term to the set of terms that it protects.

These four maps and the term metadata infrastructure from Cryptis form the
HyperCryptis ghost state and enforce the discussed constraints through the
HyperCryptis context
\coqdocdefinition{hypercryptis\_ctx}. Note that the examples above simplify away
things like message tagging and the side conditions saying that terms have been
generated, for brevity. We refer the reader to our artifact for the
precise definitions.

\subsection{The symbolic IND-CPA game}
\label{sec:design-ind-cpa}
We now turn to the IND-CPA game of \cref{fig:ind-cpa-game}, which captures the
confidentiality guarantees of asymmetric encryption.
First, we generate a pair of asymmetric encryption keys, \coqdocvariable{sk$_A$}
and \coqdocvariable{pk$_A$}, and send the public key \coqdocvariable{pk$_A$} to
the network.  Since we assume that the attacker has complete control over the
network, this has the effect of adding the public key to the attacker's
knowledge.  Next, the game asks the attacker to choose two plaintext messages
\coqdocvariable{msg$_0$} and \coqdocvariable{msg$_1$}, which we model simply by
receiving these two messages from the network.  We choose one of them to
encrypt, \coqdocvariable{msg}, based on a boolean flag \coqdocvariable{b} that
is passed in as a parameter to the game and is not directly accessible to the
attacker.  We encrypt \coqdocvariable{msg}, send it to the network, and then ask
the attacker to guess which message was encrypted (that is, the value of
\coqdocvariable{b}).
\begin{figure}[!t]
  \small
  \input{ind_cpa_game}
  \caption{The IND-CPA game.}
  \label{fig:ind-cpa-game}
\end{figure}

Our goal is to prove that the attacker cannot learn anything about which message
was encrypted, even though it chose both messages and sees the resulting
ciphertext.  As discussed in \cref{sec:bg-indistinguishability}, we ask whether
the value of \coqdocvariable{b} can affect the possible outcomes of the game,
which we state in the HyperCryptis program logic as
\[
  \coqdocdefinition{alice}~\coqdocvar{b} \precsim
  \coqdocdefinition{alice}~\coqdocvar{b}' : \coqdocdefinition{lrel\_bool}.
\]
The relation \coqdocdefinition{lrel\_bool} requires the two runs to return
equal booleans, so the statement says that, if the game outputs a bit
\coqdocvariable{r} for some value of \coqdocvariable{b}, it can also output
\coqdocvariable{r} for the opposite value of \coqdocvariable{b}.

HyperCryptis provides a series of rules to prove such refinement statements.
Because most rules follow those of ReLoC~\cite{frumin_reloc_2021}, we will focus
on the main additions provided by HyperCryptis.  The ReLoC rules that
we need are
few (\cref{fig:cpa-rules}, top).  \textsc{Bind} relates two programs piece by
piece, \textsc{Pure-L} and \textsc{Pure-R} execute pure steps, such as
conditionals, on each side independently, and \textsc{Val} relates
two values.  The most basic rules of
HyperCryptis are those that govern the interaction with the attacker
(\cref{fig:send-recv}). %

\begin{figure}[!t]
  \small
  \begin{mathpar}
    \inferrule*[right=\textsc{Bind}]
    {\coqdocvar{e} \precsim \coqdocvar{e}' : A \\
      \forall \coqdocvar{v}\, \coqdocvar{v}'.\ A\ \coqdocvar{v}\ \coqdocvar{v}'
    \wand K[\coqdocvar{v}] \precsim K'[\coqdocvar{v}'] : B}
    {K[\coqdocvar{e}] \precsim K'[\coqdocvar{e}'] : B}
    \and
    \inferrule*[right=\textsc{Val}]
    {A\ \coqdocvar{v}\ \coqdocvar{v}'}
    {\coqdocvar{v} \precsim \coqdocvar{v}' : A}
    \and
    \inferrule*[right=\textsc{Pure-L}]
    {\coqdocvar{e}_1 \to_{\mathsf{pure}} \coqdocvar{e}_2 \\
    K[\coqdocvar{e}_2] \precsim \coqdocvar{e}' : A}
    {K[\coqdocvar{e}_1] \precsim \coqdocvar{e}' : A}
    \and
    \inferrule*[right=\textsc{Pure-R}]
    {\coqdocvar{e}_1' \to_{\mathsf{pure}} \coqdocvar{e}_2' \\
    \coqdocvar{e} \precsim K'[\coqdocvar{e}_2'] : A}
    {\coqdocvar{e} \precsim K'[\coqdocvar{e}_1'] : A}
    \and
    \inferrule*[right=\textsc{KeyGen}]
    { }
    {{
        \begin{array}{@{}l@{}}
          \coqdocdefinition{mk\_aenc\_key}~() \precsim
          \coqdocdefinition{mk\_aenc\_key}~() : \{(\coqdocvar{sk},
            \coqdocvar{sk}') \mid {} \cr
            \quad \coqdocdefinition{linked}~\coqdocvar{sk}~\coqdocvar{sk}' \ast
            \PUB{\coqdocdefinition{pkey}~\coqdocvar{sk}}
          {\coqdocdefinition{pkey}~\coqdocvar{sk}'}\}
    \end{array}}}
    \and
    \inferrule*[right=\textsc{Eq}]
    {\PUB{\coqdocvar{t}_1}{\coqdocvar{t}_1'} \\
    \PUB{\coqdocvar{t}_2}{\coqdocvar{t}_2'}}
    {\coqdocvar{t}_1 = \coqdocvar{t}_2 \precsim
    \coqdocvar{t}_1' = \coqdocvar{t}_2' : \coqdocdefinition{lrel\_bool}}
  \end{mathpar}
  \caption{Proof rules for IND-CPA: ReLoC (top), HyperCryptis (bottom).}
  \label{fig:cpa-rules}
\end{figure}
\begin{figure}[!t]
  \small
  \begin{mathpar}
    \inferrule
    {\PUB{\coqdocvar{t}}{\coqdocvar{t}'}}
    {\coqdocdefinition{send}~\coqdocvar{t} \precsim
      \coqdocdefinition{send}~\coqdocvar{t}' :
    \coqdocdefinition{lrel\_unit}}
    \and
    \inferrule
    { }
    {\coqdocdefinition{recv}~() \precsim
    \coqdocdefinition{recv}~() : \coqdocdefinition{lrel\_term}}
  \end{mathpar}
  \caption{Proof rules for the network.}
  \label{fig:send-recv}
\end{figure}

The first rule says that we can relate two calls to \coqdocdefinition{send} as
long as the message sent on the left-hand-side execution is \emph{publicly
related} to the one on the right-hand-side execution, in the sense of
$\PUB{\cdot}{\cdot}$ (\cref{sec:design-aenc}).  Dually, the second rule
says that we can relate two calls to \coqdocdefinition{recv}, and the two
received messages are guaranteed to be publicly related.  These rules
force us to match each network action on the left
to one on the right to guarantee indistinguishability: if the left execution
sends a message, the right execution should do the same; otherwise, the attacker
would be able to distinguish them.  Between these synchronization points, the
control flow of the two runs may differ arbitrarily.

\subsubsection{Reasoning about the game}

We can prove that the IND-CPA game is secure by analyzing the executions of
\coqdocdefinition{alice} on \coqdocvariable{b} and \coqdocvariable{b'} side by
side, one function at a time.  We will give a brief sketch of the proof.

The proof works by leveraging the rules of \cref{fig:cpa-rules},
together with those of \cref{fig:nondet-aenc-rule,fig:send-recv}.  All of
these rules are simplified for presentation; our artifact contains their precise
versions. %

\textsc{KeyGen} says that \coqdocdefinition{mk\_aenc\_key} returns secret keys
\coqdocvariable{sk$_A$} and \coqdocvariable{sk'$_A$} that are
\coqdocdefinition{linked}, and whose public keys \coqdocvariable{pk$_A$} and
\coqdocvariable{pk'$_A$} are publicly related.  The public keys are therefore
safe to leak to the attacker by using the rule for \coqdocdefinition{send}.  The
secret keys are only lazily linked, so we can still decide their fate.
For IND-CPA, we update them from \coqdocconstructor{Pending} to
\coqdocconstructor{Secret}, so the attacker will never be able to access
them.  This is a ghost update on the state maps of \cref{sec:design-aenc}, where a
\coqdocconstructor{Pending} entry can always grow into
\coqdocconstructor{Secret}.
After the two calls to \coqdocdefinition{recv}, we need to send the selected
ciphertexts, which we can do, provided that the encryption results are publicly
related.  For this, we use the rule for \coqdocdefinition{nondet\_aenc}.
Since the secret keys are \coqdocconstructor{Secret}, its second premise holds
even though \coqdocvariable{msg} and \coqdocvariable{msg'} may differ.  After
symbolically executing the two calls to encryption, we end up with two related
ciphertexts that can be sent to the network.  When we receive the
attacker's guess, we check if it is equal to true.  By
\textsc{Eq}, this test is guaranteed to produce the \emph{same}
result on the left
and on the right, provided that the inputs are publicly related (on
  constants such as \hlkw{true}, being publicly related
coincides with being equal).

\subsubsection{Security against any attacker}
\label{sec:design-attacker}

So far, we have left the network implicit.  In our development, it is a channel
shared by the protocol and the attacker (\cref{fig:channel-impl}).
We create a memory location and
hand the send and receive functions to the protocol as a pair.
\coqdocdefinition{send} forks off a \coqdocdefinition{sender} thread that
repeatedly stores the message in the location, while \coqdocdefinition{recv}
reads whatever the location holds at that moment.  The nondeterministic thread
scheduler gives us dropping, duplication, reordering, and delaying of messages
for free.  The relation \coqdocdefinition{lrel\_channel} relates two channels
whose send functions take messages related by $\PUB{\cdot}{\cdot}$ and whose
receive functions produce messages related by $\PUB{\cdot}{\cdot}$, and two
channels created by \coqdocdefinition{mk\_channel} are related in this way.
The protocol takes the channel as an argument, so the refinement for
\coqdocdefinition{alice} is in fact stated at
$\coqdocdefinition{lrel\_channel} \to \coqdocdefinition{lrel\_bool}$, and the
rules of \cref{fig:send-recv} hold for any two related channels.
\begin{figure}[!t]
  \small
  \input{channel_impl}
  \caption{The communication channel.}
  \label{fig:channel-impl}
\end{figure}

The refinement above concerns \coqdocdefinition{alice} alone.  To turn it into a
security statement, we run it against an attacker, which is a program that
takes the channel as an argument (\cref{fig:lrel-attacker}).
$\coqdocdefinition{run\_network}~\coqdocvar{adv}~\coqdocvar{f}$ creates a
channel, forks the attacker \coqdocvar{adv} on it, and passes it to the protocol
\coqdocvar{f}.  Two attackers \coqdocvar{adv} and \coqdocvar{adv}$'$ are
\emph{valid} if
$\coqdocvar{adv} \precsim \coqdocvar{adv}' : \coqdocdefinition{lrel\_attacker}$,
where
$\coqdocdefinition{lrel\_attacker} = \coqdocdefinition{lrel\_channel} \to
\coqdocdefinition{lrel\_unit}$ relates attackers that, given related channels,
send only publicly related messages.  To show that validity is a
meaningful notion of an attacker, we give attackers
the primitives of HyperCryptis as oracle functions that work on an abstract type
of terms, and prove that every attacker that is well typed against these oracles is
valid when paired with itself (\cref{fig:attacker-oracles}, where $\alpha$ and
$\chi$ are the abstract types of terms and channels).  The abstract type ensures that such an attacker can
inspect terms only through the primitives, such as decryption and equality
tests.
\begin{figure}[!t]
  \small
  \input{lrel_attacker}
  \caption{The relational attacker.}
  \label{fig:lrel-attacker}
\end{figure}
\begin{figure}[!t]
  \small
  \[
    \begin{array}{@{}l@{\;:\;}l@{}}
      \coqdocdefinition{tint} & \ensuremath{\integers} \to \alpha \\
      \coqdocdefinition{to\_int} & \alpha \to \coqdocinductive{unit}
      + \ensuremath{\integers} \\
      \coqdocdefinition{tuple} & \alpha \to \alpha \to \alpha \\
      \coqdocdefinition{untuple} & \alpha \to \coqdocinductive{unit}
      + \alpha \times \alpha \\
      \coqdocdefinition{pkey}, \coqdocdefinition{hash} & \alpha \to \alpha \\
      \coqdocdefinition{mk\_nonce} & \coqdocinductive{unit} \to \alpha
    \end{array}
    \quad
    \begin{array}{@{}l@{\;:\;}l@{}}
      \coqdocdefinition{seal} & \alpha \to \alpha \to \alpha \\
      \coqdocdefinition{open} & \alpha \to \alpha \to
      \coqdocinductive{unit} + \alpha \\
      \coqdocdefinition{eq\_term} & \alpha \to \alpha \to
      \coqdocinductive{bool} \\
      \coqdocdefinition{send} & \chi \to \alpha \to \coqdocinductive{unit} \\
      \coqdocdefinition{recv} & \chi \to \alpha \\
      \coqdocvar{adv} & \chi \to \coqdocinductive{unit}
    \end{array}
  \]
  \[
    \Gamma_{\mathsf{prims}} \vdash \coqdocvar{adv} : \chi \to
    \coqdocinductive{unit}
    \implies
    \coqdocdefinition{attacker\_valid}~\coqdocvar{adv}~\coqdocvar{adv}
  \]
  \caption{Attacker oracles (selected) and the validity of typed attackers.}
  \label{fig:attacker-oracles}
\end{figure}

The adequacy theorem of HyperCryptis builds on the soundness of ReLoC
(\cref{sec:bg-reloc}):
\begin{mathpar}
  \inferrule
  {\coqdocdefinition{attacker\_valid}~\coqdocvar{adv}~\coqdocvar{adv}' \\\\
    \coqdocvar{f} \precsim \coqdocvar{f}' : \coqdocdefinition{lrel\_channel} \to
  \mathopen{[\![} \tau \mathclose{]\!]}}
  {\coqdocdefinition{run\_network}~\coqdocvar{adv}~\coqdocvar{f} \ctxrefines
  \coqdocdefinition{run\_network}~\coqdocvar{adv}'~\coqdocvar{f}' : \tau}
\end{mathpar}
Our refinement for \coqdocdefinition{alice} holds for any two booleans, so the
theorem applies in both directions.  The result is our security statement for
the game, which mentions neither Iris nor HyperCryptis.
\begin{theorem}[IND-CPA]
  Let \coqdocvar{adv} be an attacker that is well typed against the oracles of
  \cref{fig:attacker-oracles}, and let \coqdocvar{b} and \coqdocvar{b}$'$ be
  booleans.  Then
  \begin{align*}
    &
    \coqdocdefinition{run\_network}~\coqdocvar{adv}~(\coqdocdefinition{alice}~\coqdocvar{b})
    \ctxequiv{} \\
    & \quad
    \coqdocdefinition{run\_network}~\coqdocvar{adv}~(\coqdocdefinition{alice}~\coqdocvar{b}')
    : \coqdocinductive{bool}.
  \end{align*}
  In particular, from any initial heap, the game with \coqdocvar{b} has an
  execution that returns a boolean \coqdocvar{r} if and only if the game with
  \coqdocvar{b}$'$ has one.
\end{theorem}
Both games are closed programs, so a context can observe only their results,
and the second statement, which takes the empty context, carries the content of
the first.  Our mechanized theorem is slightly more general, and holds for any two
attackers that are valid in both directions.

\section{Proof rules}
\label{sec:proof-rules}
The proof of IND-CPA uses only a handful of rules.  The other case studies need
more: rules for the primitives that compute deterministically on terms, ghost
updates that decide how the two runs treat a term, a way to reuse the reasoning
of Cryptis on each side, and contracts for the primitives that the attacker
calls.  As before, we show simplified
rules, and only the left-hand version of rules about one run, since the
right-hand versions are symmetric.

\subsection{Deterministic primitives}
Apart from the generation of nonces and keys, every primitive of Cryptis
computes a function on terms.  Encryption and signing
build a \coqdocconstructor{TSeal}, decryption and verification inspect one,
hashing builds a \coqdocconstructor{THash}, and \coqdocdefinition{tuple} builds
a pair.  For each such primitive \coqdocvar{f}, with term-level function
$\overline{\coqdocvar{f}}$, HyperCryptis has a rule that computes the result on
one side:
\begin{mathpar}
  \inferrule*[right=\textsc{Prim-L}]
  {K[\overline{\coqdocvar{f}}(\coqdocvar{t}_1, \ldots, \coqdocvar{t}_n)]
  \precsim \coqdocvar{e}' : A}
  {K[\coqdocvar{f}~\coqdocvar{t}_1 \ldots \coqdocvar{t}_n] \precsim
  \coqdocvar{e}' : A}
\end{mathpar}
Together with \textsc{Pure-L} and \textsc{Pure-R}, these rules let a
proof follow
each run on its own between two network operations.  For instance, the NSL
proofs decrypt and take apart the messages that they receive on each side
separately, and only relate the two runs again when they send their reply.

\subsection{Ghost updates}
\begin{figure}[!t]
  \small
  \begin{mathpar}
    \inferrule*[right=\textsc{Publish}]
    {\tok(\coqdocvar{t}) \ast \tok(\coqdocvar{t}') \\
      \Box\,(\coqdocdefinition{publicly\_linked}~\coqdocvar{t}~\coqdocvar{t}'
    \wand \PUB{\coqdocvar{t}}{\coqdocvar{t}'})}
    {\upd \PUB{\coqdocvar{t}}{\coqdocvar{t}'}}
    \and
    \inferrule*[right=\textsc{Seal}]
    {\sealtok(\coqdocvar{k}, \coqdocvar{k}') \\
      \Box\,(\coqdocdefinition{publicly\_linked}~\coqdocvar{c}~\coqdocvar{c}'
    \wand \PUB{\coqdocvar{c}}{\coqdocvar{c}'})}
    {\upd \PUB{\coqdocvar{c}}{\coqdocvar{c}'}}
    \and
    \inferrule*[right=\textsc{SymSeal}]
    {\coqdocdefinition{linked}~\coqdocvar{k}~\coqdocvar{k}' \\
      \Box\,(\PUB{\coqdocvar{k}}{\coqdocvar{k}'} \to
      \PUB{\coqdocvar{t}}{\coqdocvar{t}'}) \\
    \sealtok(\coqdocvar{k}, \coqdocvar{k}')}
    {\upd \PUB{\coqdocdefinition{senc}~\coqdocvar{k}~\coqdocvar{t}}
    {\coqdocdefinition{senc}~\coqdocvar{k}'~\coqdocvar{t}'}}
    \and
    \inferrule*[right=\textsc{Secret}]
    {\tok(\coqdocvar{n})}
    {\upd \coqdocvar{n} \gmapsto \coqdocconstructor{Secret}}
    \and
    \inferrule*[right=\textsc{SecretStep}]
    {\coqdocvar{s} \gmapsto \coqdocconstructor{Secret} \\
    \tok(\coqdocvar{t})}
    {\upd \coqdocvar{t} \gmapsto \coqdocconstructor{Secret}}
    \and
    \inferrule*[right=\textsc{Protect}]
    {\tok(\coqdocvar{s}) \\
    \coqdocvar{s} = \coqdocvar{n} \lor \coqdocvar{s} \prot \coqdocvar{r}}
    {\upd \coqdocvar{t} \prot \coqdocvar{s}}
    \and
    \inferrule*[right=\textsc{Link}]
    {\coqdocvar{t} \prot \coqdocvar{s} \\ \coqdocvar{t}' \prot \coqdocvar{s}' \\
    \tok(\coqdocvar{t}) \ast \tok(\coqdocvar{t}')}
    {\upd \coqdocdefinition{linked}~\coqdocvar{t}~\coqdocvar{t}'}
  \end{mathpar}
  \caption{Ghost updates.}
  \label{fig:ghost-updates}
\end{figure}
Most of the reasoning about $\PUB{\cdot}{\cdot}$ happens through ghost updates
that a proof applies between two program steps
(\cref{fig:ghost-updates}).  We write
$\tok(\coqdocvar{t})$ for the part of the token of \coqdocvar{t} that is
reserved for the state maps, and
$\sealtok(\coqdocvar{k}, \coqdocvar{k}')$ for the parts of the tokens of the
seeds of \coqdocvar{k} and \coqdocvar{k}$'$ that are reserved for ciphertexts
under these keys.  Finally, $\coqdocvar{t} \prot \coqdocvar{s}$ is the
protection relation of \cref{sec:design-chains}: the immediate subterm
\coqdocvar{s} protects \coqdocvar{t}.  In the
rules, \coqdocvar{n} is a fresh nonce, \coqdocvar{s} an immediate subterm of
\coqdocvar{t}, and \coqdocvar{c} and \coqdocvar{c}$'$ are sealed under
\coqdocvar{k} and \coqdocvar{k}$'$.

\textsc{Publish} relates two fresh terms, provided that linking them publicly
is enough for $\PUB{\cdot}{\cdot}$; the IND-CPA proof uses it for the public
keys.  \textsc{Seal} does the same for two ciphertexts or signatures produced by
honest parties, and spends the tokens of the seeds of their keys instead of
their own.  The NSL proofs use it for their messages, and the vote proof for its
signed ballots.  \textsc{SymSeal} relates two symmetric encryptions under linked
keys, provided that a leak of the keys would make the payloads related, which
is what the channel of the key-value store needs.  \textsc{Secret} and
\textsc{SecretStep} mark a fresh nonce, and the terms built on top of it, as
\coqdocconstructor{Secret}, which is how the case studies keep their secret
keys and session keys away from the attacker.  \textsc{Protect} builds the
protection chains from a fresh nonce, and
\textsc{Link} relates two protected terms lazily, as the payloads of honest
encryptions require.  The rule for \coqdocdefinition{nondet\_aenc}
(\cref{fig:nondet-aenc-rule}) packages \textsc{Protect}, \textsc{Link}, and
\textsc{Seal} for its fresh nonce, its payload, and its ciphertext.

\subsection{Reusing Cryptis}
HyperCryptis keeps the reasoning principles of Cryptis available on each side.
The term metadata of Cryptis, and the predicate that says which terms have been
generated, have counterparts for the right run, so a proof can state the same
kind of invariant about either run.  The NSL proofs, for instance, keep one
invariant per honest key that lists the ciphertexts encrypted under it, in the
style of the invariants of Cryptis, and use the decryption rules on each side to
learn from it which message they have received.  On the left, any weakest
precondition of the program logic of Cryptis can be used directly:
\begin{mathpar}
  \inferrule*[right=\textsc{WP-L}]
  {\mathrm{WP}\ \coqdocvar{e}\ \{\coqdocvar{v}.\ K[\coqdocvar{v}] \precsim
  \coqdocvar{e}' : A\}}
  {K[\coqdocvar{e}] \precsim \coqdocvar{e}' : A}
\end{mathpar}
On the right, we must instead construct the steps that the program takes.  A weakest precondition does not guarantee that the program
terminates, so it cannot provide these steps.  HyperCryptis therefore
derives the
right-hand rules for the primitives from the total-correctness specifications of
Cryptis, which guarantee that each primitive terminates with the expected
term.

\subsection{Primitives for the attacker}
Every primitive that the attacker may call satisfies a contract that reads its
type with \coqdocdefinition{lrel\_term} for the abstract type of terms.  For
example,
\begin{align*}
  \coqdocdefinition{tuple} &\precsim \coqdocdefinition{tuple} :
  \coqdocdefinition{lrel\_term} \to \coqdocdefinition{lrel\_term} \to
  \coqdocdefinition{lrel\_term},\\
  \coqdocdefinition{open} &\precsim \coqdocdefinition{open} :
  \coqdocdefinition{lrel\_term} \to \coqdocdefinition{lrel\_term} \to
  \coqdocinductive{unit} + \coqdocdefinition{lrel\_term},\\
  \coqdocdefinition{eq\_term} &\precsim \coqdocdefinition{eq\_term} :
  \coqdocdefinition{lrel\_term} \to \coqdocdefinition{lrel\_term} \to
  \coqdocdefinition{lrel\_bool}.
\end{align*}
These contracts say that $\PUB{\cdot}{\cdot}$ is closed under the operations
of the attacker.  Decrypting publicly related ciphertexts with publicly related
keys, for instance, either fails in both runs or gives publicly related
payloads, and comparing publicly related terms gives the same answer in both
runs.  Together with the fundamental property of ReLoC, they show
that every attacker written against the oracles of
\cref{sec:design-attacker} is valid.
\section{Case studies}
\label{sec:case-studies}

We verified five case studies in Rocq (\cref{tab:case-studies}).  Each one
ends in a contextual equivalence between two versions of a game, run against
any pair of valid attackers.  The HyperCryptis library consists of about 9,000
lines of Rocq, and the case studies of about 4,900.  As in
\cref{sec:design-ind-cpa}, the figures of this section leave the network channel
implicit.
\begin{table}[!t]
  \centering
  \small
  \caption{Case studies and their size in lines of Rocq (programs and games /
  proofs; a single number counts both).}
  \label{tab:case-studies}
  \begin{tabular}{@{}lp{3.6cm}r@{}}
    \hline
    Case study & Property & Lines \\
    \hline
    IND-CPA & confidentiality of encryption & 193 \\
    IND-CCA2 & confidentiality with a decryption oracle & 456 \\
    NSL & real-or-random secrecy of the session key & 188 / 1508 \\
    Vote & vote privacy & 240 / 1088 \\
    Store & order of writes over an NSL session & 212 / 1040 \\
    \hline
  \end{tabular}
\end{table}

\subsection{IND-CCA2}
The IND-CCA2 game extends the IND-CPA game of \cref{sec:design-ind-cpa} with a
decryption oracle (\cref{fig:ind-cca2-oracle}), which Alice forks before she
publishes her public key.  The oracle receives any number of terms from the
attacker, decrypts each of them with Alice's secret key, and sends back the
payload.  It sends a constant instead when decryption fails or when the term is
the challenge ciphertext, which Alice stores in the reference
\coqdocvar{chal} once she has produced it.  The oracle runs concurrently with
Alice, so the attacker may query it before, during, and after the challenge.
\begin{figure}[!t]
  \small
  \input{ind_cca2_oracle}
  \caption{The decryption oracle of the IND-CCA2 game.}
  \label{fig:ind-cca2-oracle}
\end{figure}

We maintain an invariant about the two references, with two phases.  Before
the challenge, both references are empty, and we keep in the invariant the
parts of the tokens of Alice's key that are reserved for ciphertexts
(\cref{sec:design-aenc}).  Since no honest ciphertext under the key exists yet,
any term that decrypts was built by the attacker, and its payload is publicly
related.  When Alice produces the challenge, we spend the part of the tokens for
its ciphertexts to link them publicly, and the references then hold the two
challenge ciphertexts.  A query thus falls into the same case in both runs.  It
fails to decrypt, it decrypts to publicly related payloads, or it is linked to
the challenge.  In the last case, the partial bijection guarantees that the
oracle's equality test against the challenge succeeds in both runs, so the
oracle refuses in both.  Under perfect encryption, IND-CPA and
IND-CCA2 hold almost by construction.  They serve to validate the logic, and
IND-CCA2 shows how an invariant about a concurrent oracle combines with
$\PUB{\cdot}{\cdot}$.

\subsection{Real-or-random secrecy for NSL}
\label{sec:cs-nsl}
The Needham--Schroeder--Lowe protocol (NSL) lets an initiator $I$ and a
responder $R$ agree on a session key.  They exchange the messages
$\{m_1, n_I, \mathit{pk}_I\}_{\mathit{pk}_R}$,
$\{m_2, n_I, n_R, \mathit{pk}_R\}_{\mathit{pk}_I}$, and
$\{m_3, n_R\}_{\mathit{pk}_R}$, where $m_1$, $m_2$, and $m_3$ are tags and
$n_I$ and $n_R$ are fresh nonces.  Each party then derives the session key from
the two public keys and the two nonces.  Our case study runs the Cryptis
implementation of NSL unchanged.  Unlike the IND-CPA game, it uses the
deterministic encryption of Cryptis.  Its ciphertexts are still fresh, because
each payload contains a fresh nonce.

Cryptis proves that the attacker never learns the session key.  Real-or-random
secrecy is stronger: at the end of a session, the game reveals either the real
session key or a fresh one, and the attacker must not be able to tell which.
\Cref{fig:nsl-ror} shows the game for the responder.  It generates the keys of
$I$ and $R$, sends their public keys to the network, and lets the attacker
choose the peer \coqdocvar{pk$_X$} of the initiator.  The attacker may thus run
a session with $I$ itself, using a key of its own.  The responder runs one
session with whoever contacts it.  If its peer is $I$, it reveals the real key
when \coqdocvar{b} is true and a fresh key otherwise.  If its peer is the
attacker, it reveals nothing, since the attacker knows that session key anyway.
A second game does the same for the initiator.
\begin{figure}[!t]
  \small
  \input{nsl_ror}
  \caption{The real-or-random game for the NSL responder.}
  \label{fig:nsl-ror}
\end{figure}

The two runs differ only in the key that is revealed at the end, but we must
still show that they send related messages until then.  For this, we need to
know what each party decrypts.  For each honest key, we maintain an invariant
that lists the ciphertexts that honest parties have encrypted under it, together
with what their payloads contain.  When a party decrypts a message, the
decryption fails in both runs, or yields a payload that the attacker built, or
yields one of the listed ciphertexts.  In the last case, the invariant tells us
who sent the message and which nonces it contains.

The honest nonces never reach the attacker, so neither does the session key
derived from them.  At the end, we relate the real session key revealed in one
run to the fresh key revealed in the other.  Both keys are secret, so the
attacker has seen neither of them, and relating them cannot contradict anything
that it has observed.  Relating the session key spends its tokens, so we can do
it only once, which is necessary, since relating it twice would tie it to two
different fresh keys.  The code of NSL comes from Cryptis, but these relational
proofs are new.

\subsection{Vote privacy}
In our election, each voter encrypts its vote with
\coqdocdefinition{nondet\_aenc} under the public key of an arbitrator, signs the
ciphertext with its own key, and sends the result (\cref{fig:vote-ballot}).
\begin{figure}[!t]
  \small
  \input{vote_ballot}
  \caption{Voters in the election.}
  \label{fig:vote-ballot}
\end{figure}  The arbitrator records
the ballots that carry a valid signature of a voter, in any order, and waits
until every voter has voted.  It then decrypts the ballots, counts the votes in
an AVL tree that starts with every candidate, and publishes the tally.  We prove
that the attacker cannot tell apart two elections whose lists of votes are
permutations of each other, for any number of voters and candidates.
The same voter may thus vote differently in the two runs.  The attacker controls
the order in which the ballots arrive, can replay or drop them, and can send
ballots of its own.  The arbitrator ignores ballots that do not verify under
the key of a voter, and an election in which the attacker
withholds a ballot never publishes a tally in either run.

We relate the key pair of each voter to its vote on the left and its vote on
the right.  The ballots encrypt different votes in the two runs, which the rule
of \cref{fig:nondet-aenc-rule} allows because the arbitrator's secret key never
reaches the attacker.  We keep the tokens of each signing key in an invariant
until the voter signs its ballot.  We then spend them to link the ballot
publicly, and mark the key as used with term metadata.  Since each signing key signs a single ballot, we know that a public message is either the ballot of a given voter in
both runs or in neither, so the arbitrator accepts the same ballots in both
runs.  Finally, the tally does not depend on the order in which the ballots
arrive or on the permutation of the votes, which we prove with lemmas about
counting in the AVL tree.

\subsection{A key-value store over NSL}
Our last case study composes NSL with an application.  After an NSL handshake,
a client and a server exchange messages encrypted with the session key.  Each
message carries the role of its sender and a counter, and a party accepts only
messages from the other role with the counter that it expects, which protects
against replays and reordering.  On top of this channel, the client sends a
sequence of remote calls to a key-value store, backed by an AVL tree on the
server, and finally reads one key and sends the result to the attacker.  We
prove that the attacker cannot tell in which order the client writes to
distinct keys.

The two runs send their writes in different orders, so the $n$-th request
differs between them.  The requests are encrypted under the secret session key,
so their ciphertexts are related even though their payloads are not.  We reuse the proofs of the NSL initiator and responder from
\cref{sec:cs-nsl} unchanged, though not those of its game, instantiated with a session
predicate that makes the session key secret and sets up an invariant for the
channel.  In this invariant, we keep, for each direction, a log of the pairs of
messages sent so far, together with the tokens for the messages not sent
yet.  A message that decrypts was therefore sent by the honest party, and
decrypts to the same logged pair in both runs.  Each reply of the server is the
same in both runs, and the final read returns the same value, because writes
to distinct keys commute.

\subsection{Proof effort}
About half of the HyperCryptis library, roughly 4,700 lines, consists of the
invariant of \cref{sec:design-aenc} and the lemmas that update it; the rest
covers the primitives, the network, the attacker, and adequacy.  The proofs of
the case studies take about 1,000 to 1,500 lines each for NSL, the
election, and the store (\cref{tab:case-studies}).  Most of their
protocol-specific content lies in a few invariants: the invariants per key of
NSL, the invariants on ballots and on the encrypted votes of the election, and
the logs of the channel of the store.  The steps between them are applications
of the rules of \cref{sec:proof-rules}.  Proofs also compose: the store proof
reuses about 1,200 lines of NSL proofs without change, by instantiating their
predicate on sessions.

\subsection{Limitations}
Some restrictions of our case studies are choices rather than limits of the
logic.  The NSL games have a single initiator session and a single responder
session, and the IND-CPA and IND-CCA2 games have a single challenge, whereas the
election handles any number of voters.  Games with more sessions or more
challenges would need new proofs, but no change to the logic, which supports any
number of threads.

Other restrictions come from the logic and from the model.  The rules for
encryption make us decide, when we apply them, whether a key will ever reach
the attacker (\cref{sec:design-aenc}).  We therefore cannot yet reason about a
key that is compromised later in a run, and none of our case studies lets the
attacker compromise the long-term keys of honest parties.  Diffie--Hellman
terms, which Cryptis supports, can be computed in each run, but
$\PUB{\cdot}{\cdot}$ has no case for them yet, so they cannot be sent to the
network.  Our guarantees are
possibilistic and symbolic.  They do not bound the probability of an attack,
and they rely on perfect cryptographic primitives.  Symbolic terms also have no
length, so the requirement of the computational IND-CPA game that the two
messages have the same length has no counterpart in ours.

\section{Related Work}
\label{sec:related}

\subsubsection*{Automated provers}
ProVerif~\cite{blanchet_modeling_2016} proves equivalence properties for an
unbounded number of sessions through
diff-equivalence~\cite{BlanchetAF08}, which writes the two protocols
as a single process with \emph{diff} terms and requires every step of
one run to match the same step of the other.  Later work relaxes this
requirement with barriers~\cite{BlanchetS16} and with a more flexible matching
of sessions~\cite{cheval_indistinguishability_2023}, but the two runs must still
follow the same control flow.  Tamarin~\cite{meier_tamarin_2013} supports a
similar diff-based notion of observational equivalence.
Diff-equivalence is strictly stronger than trace equivalence, because the two
processes must also take the same internal steps, and it is too strong to
establish vote privacy for many voting protocols, or
unlinkability~\cite{delaune_survey_2017}.
DeepSec~\cite{cheval_deepsec_2024} decides trace equivalence itself, but only
for a bounded number of sessions, a setting for which many decision procedures
exist~\cite{delaune_survey_2017,rakotonirina_decision_2024}.  Other automated tools, such
as Scyther~\cite{cremers_scyther_2008,
cremers_unbounded_2008} and Verifpal~\cite{kobeissi_toy_2026}, focus mainly on
trace properties.  These tools are fully automatic and have been applied to large protocols, such
as TLS 1.3~\cite{cremers_comprehensive_2017}, Signal's Double
Ratchet~\cite{cheval_automated_2026}, and Internet
voting~\cite{cheval_simultaneously_2026}.  The voting framework illustrates
both their strength and the cost of diff-equivalence.  It covers an unbounded
number of elections and voters, corrupted voters and authorities, and
verifiability, none of which our election does.  Its tally,
however, outputs the decrypted
votes without counting them, and the swap of the two ballots that
diff-equivalence requires is done by hand and justified on paper.  Our election
counts the votes with a program that uses a mutable tree, and its proof is
machine checked throughout.

Squirrel~\cite{baelde_interactive_2021} is the closest tool in spirit.  It is
an interactive prover for indistinguishability with an unbounded number of
sessions, and its guarantees are computational, which is stronger than ours.
Its protocols are models written in a process calculus rather than programs,
the two protocols that it compares must have the same actions and execute in
lockstep, and it does not compose the proof of a protocol with proofs about
the application code that uses it.  HyperCryptis gives up
computational guarantees in exchange for proofs about programs in a
higher-order language with state and concurrency, whose two runs need not share
their control flow, and whose proofs compose.

\subsubsection*{Logical relations and types for encryption}
Our treatment of encryption builds on the work of Sumii and
Pierce~\cite{sumii_logical_2003,SumiiP07/seal}, who proved contextual
equivalence for a $\lambda$-calculus with encryption.  Several of our
ideas are theirs, namely that encryption is a form of type
abstraction, that the attacker is an arbitrary context, and that each
secret key comes with a relation on the pairs of payloads that
it encrypts in the two runs.  Their calculus is simply typed, with neither
recursion nor state, and the relation of a key is fixed when the key is
created.  HyperCryptis carries their ideas over to an attacker that is any
program in a concurrent, higher-order language with state, and to relations
that grow as the protocol runs.  It also relates terms of different shapes,
such as a nonce in one run and a ciphertext in the other, provided both are
opaque to the attacker, and establishes these links lazily, as the attacker
gains access to terms.

Type systems have long been used to prove secrecy and authentication of
protocols~\cite{Abadi97,GordonJ03,BugliesiFM04,FournetGM07,BengtsonBFGM11,
BackesHM14}.  Cortier et al.~\cite{cortier_type_2017} extend this approach to
trace equivalence, with a type system whose judgments relate the messages of
the two processes.  Key types carry the type of their payloads, and refinement
types fix the left and the right value of a message separately, much as
$\PUB{\cdot}{\cdot}$ relates the terms of our two runs.  Type checking is
automatic, but the correspondence between the runs is fixed statically, by the
type annotations and by requiring both processes to have the same structure and
to take the same branches, and the calculus has neither fresh keys nor state.
This rules out programs such as the one in \cref{fig:nested}.  Linvill et
al.~\cite{linvill_verifying_2023} verify that two executable specifications of
a protocol produce identically distributed network traces, against a passive
observer that cannot modify messages.

\subsubsection*{Mechanized protocol verification}
DY*~\cite{bhargavan_dy_2021,wallez_dy_2026} and
Cryptis~\cite{azevedo_de_amorim_cryptis_2026} verify protocols written as
programs or executable specifications in the symbolic model with a proof
assistant, and DY* has been applied to protocols as large as
TreeKEM~\cite{wallez_treekem_2025}.  DY* also models an attacker that
compromises the state of any participant at any time, which our case studies
do not.  Arquint et al.~\cite{ArquintSM023}
verify protocol implementations modularly in separation logic.  These works
target trace properties.  HyperCryptis
brings indistinguishability to this setting; for instance, our real-or-random
proof for NSL runs the Cryptis implementation of the protocol unchanged.

\subsubsection*{Noninterference and information flow}
Information-flow control labels data as public or secret and ensures that
secret data never influences public outputs~\cite{Denning76}; noninterference
requires that what high-level users do has no effect on what low-level users
can see~\cite{goguen_security_1982}.  It has been studied for process
calculi~\cite{Hennessy05}, for session-typed
programs~\cite{DerakhshanBJ21}, and with logical relations in
Iris~\cite{GregersenBTB21}.  The closest such logic to ours is
SeLoC~\cite{FruminKB21}, which, like the ReLoC logic~\cite{frumin_reloc_2021}
that HyperCryptis builds on, is a relational separation logic for fine-grained
concurrent programs in Iris.  Noninterference requires the public
data of the two runs to be \emph{equal}.
Two ciphertexts of different plaintexts are different values, so a program that
sends them cannot be proved secure without declassifying them, which assumes
the security of encryption instead of proving it.  $\PUB{\cdot}{\cdot}$ replaces
equality with a relation that the attacker's tests cannot tell apart from it,
and noninterference is the special case in which that relation is equality.
The attackers also differ.  SeLoC's observer reads public memory, whereas ours
is a program that chooses its messages adaptively, uses honest parties as
oracles, and relays messages between sessions.  In exchange, SeLoC relates the
two runs step by step, so its guarantees cover timing and every intermediate
state of public memory, which HyperCryptis does not observe.  The two
are complementary.  HyperCryptis shows that the messages of a
protocol reveal nothing
to the network, while SeLoC-style reasoning shows that an implementation does
not leak its secrets through the way it runs.

\subsubsection*{Computational models}
Bana and Comon-Lundh~\cite{BanaC14} take a different route to the
symbolic model, with an attacker that may do anything that is not
ruled out by axioms that
state the cryptographic assumptions, such as IND-CCA2, so that symbolic proofs
of equivalence hold in the computational model.  Our primitives are perfect
instead, so our IND-CPA and IND-CCA2 games validate the logic rather than
establish new cryptographic results.  Fully computational proofs are the domain
of CryptoVerif~\cite{BlanchetJST08,Blanchet17}, which automates sequences of
games, and of relational program logics such as CertiCrypt~\cite{BartheGB09},
EasyCrypt~\cite{BartheGHB11}, and SSProve~\cite{AbateHRMWHMS21}; CryptHOL
formalizes cryptographic games in Isabelle~\cite{LochbihlerSBM19}, and
Owl~\cite{GancherGSDP23} verifies protocols with an information-flow type system
whose guarantees hold computationally.  In Iris,
Clutch~\cite{gregersen_asynchronous_2024} and
Approxis~\cite{haselwarter_approximate_2025} extend ReLoC-style refinement to
sequential probabilistic programs.  Clutch proves exact contextual
equivalences, such as those that underlie the security reduction of ElGamal,
and Approxis tracks approximation errors with error credits, which bounds the
advantage of an adversary that makes a bounded number of oracle queries.  All
of these approaches give probabilistic guarantees, which are stronger than
ours, but they mostly target sequential programs and cryptographic games rather
than concurrent protocols run by an attacker that controls the network.

\section{Conclusion}
\label{sec:conclusion}
We have presented HyperCryptis, a relational separation logic for proving
indistinguishability in the symbolic model of cryptography, for protocols
written as programs.  Its central
relation, $\PUB{\cdot}{\cdot}$, says when two terms look the same to the
attacker, and is backed by an invariant that relates the terms of the two runs
lazily, as the attacker gains access to them.  Built on Cryptis and ReLoC, and
mechanized in Rocq, HyperCryptis relates two runs of programs with state,
higher-order functions, and concurrency, whose control flow may differ between
the network operations.  Its adequacy theorem turns a proof into a contextual
equivalence against any well-typed attacker.  We used it to verify IND-CPA and
IND-CCA2, real-or-random secrecy for NSL, vote privacy for any number of voters,
and a key-value store whose proof reuses the one of NSL.

Several directions remain open.  Our case studies never let the attacker
compromise the long-term keys of honest parties.  The persistent premises of
our rules require us to decide, when we first encrypt under a key, whether it will ever
reach the attacker, and supporting compromise later in the trace would require
relating payloads at the moment their keys leak.  Our NSL games have a single
session of each role, although nothing in the logic limits the number of
threads.  Finally, our
guarantees are symbolic and possibilistic; relating them to the computational
model, for instance along the lines of Bana and Comon-Lundh~\cite{BanaC14}, is
left for future work.
\bibliographystyle{IEEEtran}
\bibliography{main}

\end{document}